\documentclass[lettersize,journal]{IEEEtran}
\usepackage{amsmath,amsfonts}
\usepackage{algorithmic}
\usepackage{algorithm}
\usepackage{array}
\usepackage{textcomp}
\usepackage{stfloats}
\usepackage{url}
\usepackage{verbatim}
\usepackage{graphicx}
\usepackage{cite}
\usepackage{xcolor}
\usepackage{tabularx}
\usepackage{colortbl}
\usepackage{subcaption}
\usepackage[normalem]{ulem}

\definecolor{softgray}{gray}{0.8}
\usepackage{eso-pic}
\newcommand{\arxivnotice}{%
  \AddToShipoutPictureFG*{%
    \AtPageLowerLeft{%
      \put(\LenToUnit{\dimexpr\paperwidth-1.2cm\relax},\LenToUnit{0.5\paperheight}){%
        \rotatebox{-90}{\makebox[0pt][c]{\footnotesize
          This work has been submitted to the IEEE for possible publication. Copyright may be transferred without notice, after which this version may no longer be accessible.}}}}}}

\DeclareCaptionFont{eightpt}{\fontsize{8}{9}\selectfont}

\graphicspath{{Figures/}}

\begin{document}
	
	\title{Early Warning of Sub-Synchronous Oscillations using Statistical Metrics of Measurement Data}
	
	\author{Luke Ian Benedetti,~\IEEEmembership{Member,~IEEE,} Robin Preece,~\IEEEmembership{Senior Member,~IEEE,} and \\ Panagiotis N. Papadopoulos,~\IEEEmembership{Member,~IEEE}
		% <-this % stops a space
		\thanks{All authors are with the Department of Electrical and Electronic Engineering, The University of Manchester, Manchester, U.K. (email: luke.benedetti@manchester.ac.uk; robin.preece@manchester.ac.uk; panagiotis.papadopoulos@manchester.ac.uk).}
		\thanks{Financial support is acknowledged from a UKRI Future Leaders Fellowship MR/Y00390X/1 (P. N. Papadopoulos and L. I. Benedetti) and EPSRC-funded Supergen Energy Networks Hub Project EP/S00078X/2 (R. Preece). All results can be fully reproduced using the methods and data described in this paper and provided references.
			For the purpose of open access, the authors have applied for a Creative Commons Attribution (CC BY) license to any Author Accepted Manuscript version arising from this submission.}
            % \thanks{This work has been submitted to the IEEE for possible publication. Copyright may be transferred without notice, after which this version may no longer be accessible.}
            % <-this % stops a space
	}
	
	% The paper headers
	\markboth{}%
	{Benedetti \MakeLowercase{\textit{et al.}}}
	
	\maketitle
    \arxivnotice
	
	\begin{abstract}
		Sub-synchronous oscillations (SSOs) are recognised as a major stability concern in converter-rich power systems. Often, such SSOs are not captured during offline simulations or connection compliance tests. Therefore, in addition to understanding conditions that incite SSOs, recognising early warning signals is increasingly necessary. This paper investigates the use of statistical metrics of stochastically-forced power system measurements as indicators of proximity to SSO-related instability. The metrics include variance, autocorrelation, covariance, and the largest eigenvalue of the covariance matrix, and their behaviour is grounded in nonlinear bifurcation theory through critical slowing down and the centre manifold theorem. They are agnostic to the underlying mechanism of the SSOs (e.g., synchronisation vs. inner controller interactions) and can be measured during ambient conditions. Using the IEEE 9-bus system, we characterise these indicators during the onset of SSOs, induced by both grid-forming and grid-following converters, and consider the potential benefits and limitations of their application to a data-driven early warning system.
		We explain the concept of modal visibility and investigate its influence on the possibility of early warning, in particular, regarding phasor measurement unit noise, stochastic excitation, and modal observability. Examples are shown where the indicators successfully flag the oncoming instability (grid-forming converter-related SSO) and where they do not (grid-following converter-related SSO).
	\end{abstract}
	
	
	\section{Introduction}
	
	\IEEEPARstart{O}{ne} of the major challenges arising due to the transition to decarbonised power systems is the introduction of novel and complex interactions and oscillations related to converter-interfaced devices. A key concern is control-induced sub-synchronous oscillations (SSOs) \cite{Gu2026} with a wide range of underlying mechanisms \cite{Fan2022,Modi2024} and behaviours. For example, SSOs have been observed at 7~Hz in West Murray, Australia \cite{Cheng2023}, at 22~Hz in the eastern U.S. \cite{Cheng2023}, and at around 30~Hz in Xinjiang, China \cite{Cheng2023},
	while Scotland has seen repeated SSOs ranging from approximately 6 Hz to 10 Hz \cite{Kawal2025}.
	A range of mitigative measures are being deployed, including improved control design, connection compliance processes, and screening metrics, amongst others. This paper focuses on early warning of SSOs which is highlighted as a key requirement for the safe operation of converter-dominated power systems \cite{Gu2026}. 
	
	A wide range of modal/system identification (sysID) techniques exist that can be used for data-driven identification and tracking of the underlying behaviour, and therefore the damping, of power system oscillations.
	However, although such methods are very powerful for oscillation tracking \cite{Mohapatra2016,Sikder2026}, they also exhibit their own limitations. For example, the need for disturbance injection and associated infrastructure to excite modes \cite{Gu2026,Boersma2021,SanchezGasca2012}. This can be avoided using highly effective ambient approaches such as the multivariate autoregressive method \cite{Sikder2026} and stochastic subspace identification \cite{Wu2016, Sun2023}, but these rely on process noise characteristic assumptions \cite{OConnell2024} and need long time windows (therefore introducing a lag in the estimation) \cite{Sikder2026}.
    Additionally, the model order must be carefully selected \cite{Sikder2026}, with too low an order potentially missing vital information or modes and too high an order resulting in spurious modes \cite{SanchezGasca2012}. Finally, the algorithmic complexity leads to a trade-off between accuracy and speed \cite{Mohapatra2016,Sun2023}.
	There also exist several methods proposed in the literature for the fast identification of SSOs after their initial onset \cite{Xie2019}. However, such methods play a reactive, rather than predictive, role.
	In terms of model-free early warning, small precursor oscillations were observed in \cite{Kawal2025} which hold promise as predictive indicators of SSOs. However, as highlighted by the authors, the underlying cause and the generalisability of such precursor oscillations are not yet clear.
	
	Alternatively, it is known that early warning signals for critical transitions, such as saddle node (voltage collapse) or Hopf bifurcations (oscillatory instability), can be derived from statistical measurements of stochastically-forced dynamical systems \cite{Scheffer2009}. This is due to a phenomenon called critical slowing down (CSD) which is a well established concept in the nonlinear dynamics and climate science tipping points literature and often manifests as increasing variance and autocorrelation of measured signals \cite{Scheffer2009}. In the power systems context, CSD
	has been shown to be visible through statistical indicators in the context of voltage instability \cite{Cotilla-Sanchez2012, Ghanavati2014,Chevalier2016} and electromechanical oscillatory instability \cite{Ghanavati2014_2}. It has even been used for the development of prediction and mitigation methods for voltage collapse \cite{Cotilla-Sanchez2012, Chevalier2019}. However, its applicability for early warning of SSOs has not previously been investigated.
	Furthermore, the largest eigenvalue of the covariance matrix is known to be a strong critical transition early warning signal \cite{Chen2019} but has not yet been tested in power systems.
	
	It should be noted that such statistical metrics are model-free, computationally efficient, and applicable in ambient conditions.
	Furthermore, they are grounded in nonlinear bifurcation theory and are theoretically generalisable to the onset of any oscillation emerging as a result of a (smooth) Hopf bifurcation.
	
	In this paper, we investigate early warning signals due to CSD in the context of power system SSOs for the first time. We consider SSOs induced by both grid-forming (GFM) and grid-following (GFL) converters, and study the impact of measurement location, the level of stochastic excitation, and phasor measurement unit (PMU) noise.
	Additionally, we go further than variance and autocorrelation by studying covariance-derived metrics. 
	The main contributions include:
	\begin{itemize}
		\item Demonstrating CSD during the onset of SSOs (related to converter-interfaced generators) for the first time, confirming its capability for early warning systems. 
		\item The mathematical explanation for the ambient visibility of an oscillatory mode during the onset of instability. This informs the investigation of the influence of stochastic excitation, choice of measurement, and phasor measurement unit noise on CSD indicators in the context of SSOs.
		\item Characterising covariance-derived metrics during the onset of SSOs and inferring their early warning capability, in particular highlighting the benefits of the largest eigenvalue of the covariance matrix, which is robust to measurement noise and removes the need to choose the measurements in advance. The indicators are compared using a proposed procedure for consistent comparison of their early warning capabilities.
	\end{itemize}
    
	The remainder of this paper is structured as follows: Section II discusses the background theory, the studied statistical metrics, and the proposed procedure for comparison of such metrics' early warning capability; Section III details power system modelling and the specific SSO case studies; Section IV outlines the results; and Section V concludes the paper.
	
	\section{Methodology}

    This section contextualises the early warning indicators that are investigated with respect to bifurcation theory and CSD. This explains why such early warning signs appear on the derived statistical metrics. Following this, the extraction of the indicators is described, including
    the signal pre-processing and the choice and calculation of the CSD metrics. Finally, an early-warning procedure is proposed which enables a consistent comparison between the evaluated metrics.
	
	\subsection{Background Theory}
	\subsubsection{Bifurcation Analysis}
	\label{sec:background}
	Power systems are complex nonlinear dynamical systems and can be modelled with differential-algebraic equations \cite{Milano2013} as
	\begin{align}
		\dot{\boldsymbol{x}} = \boldsymbol{f}(\boldsymbol{x}, \boldsymbol{y}, \boldsymbol{p}), \\
		0 = \boldsymbol{g}(\boldsymbol{x}, \boldsymbol{y}, \boldsymbol{p}),
	\end{align}
	\noindent where $\boldsymbol{f}:\mathbb{R}^N \times \mathbb{R}^{N_y} \times \mathbb{R}^{N_p} \rightarrow \mathbb{R}^N$ denotes the differential equations with $N$ dynamic states, $\boldsymbol{x}$, $N_y$ algebraic variables, $\boldsymbol{y}$, and $N_p$ parameters, $\boldsymbol{p}$. Similarly, $\boldsymbol{g}:\mathbb{R}^N \times \mathbb{R}^{N_y} \times \mathbb{R}^{N_p} \rightarrow \mathbb{R}^{N_y}$ denotes the algebraic equations/constraints. The dot operator signifies differentiation w.r.t. time. For simplification, assuming the Jacobian $\partial\boldsymbol{g}/\partial\boldsymbol{y}$ is non-singular, we can use the implicit function theorem to eliminate the algebraic variables \cite{Milano2010}, giving the ordinary differential equation (ODE) form:
	\begin{equation}
		\label{eq:ODE}
		\dot{\boldsymbol{x}} = \boldsymbol{F}(\boldsymbol{x}, \boldsymbol{p}).
	\end{equation}
	
	The work in this paper is based around the concept of bifurcation analysis which looks for qualitative changes in system dynamics due to smooth changes of parameters. In this case, we follow the branch of equilibrium solutions, $0 = \boldsymbol{F}(\boldsymbol{x}, \boldsymbol{p})$, as a parameter is varied, until the equilibrium point becomes unstable. 
	
	We are focused on the Hopf bifurcation case which represents the onset of oscillatory instability, as a pair of complex conjugate eigenvalues of the Jacobian of $\boldsymbol{F}(\boldsymbol{x})$ (evaluated at $\boldsymbol{p}$) cross the imaginary axis into the right half-plane. A non-degenerate Hopf bifurcation can be supercritical or subcritical \cite{Kuznetsov1998}. The former results in a stable limit cycle appearing around the (now oscillatory unstable) equilibrium point. This can appear as the abrupt onset of an oscillation, and if the conditions (or parameter) that caused the onset of the oscillatory instability reverse then the oscillation will suddenly disappear. This is characteristic of SSOs seen in real-world measurements \cite{Kawal2025, NESO2024SSO}. A more severe scenario is a subcritical Hopf bifurcation whereby an unstable limit cycle converges on a stable equilibrium point, after which oscillatory instability occurs without a nearby stable limit cycle \cite{Kuznetsov1998}. As such, power system variables such as currents and voltages can quickly swing to dangerous levels. However, it is worth noting that statistical indicators of CSD will be present regardless of the type of Hopf bifurcation or the underlying mechanism of the oscillation (e.g., synchronisation vs. inner controller interactions), as shown in Section \ref{sec:CSD}.
	
	\subsubsection{Critical Slowing Down}
	\label{sec:CSD}
	As the eigenvalue gets closer to the imaginary axis, the damping time constant ($-1/\Re(\lambda)$, where the corresponding pair of complex conjugate eigenvalues are $\lambda = \sigma \pm j\omega$) will get larger. Hence, the system will take longer to return to the equilibrium when subjected to stochastic perturbations and therefore exhibit CSD. This can manifest as increasing variance and lag-1 autocorrelation
	in the time-domain measurements \cite{Cotilla-Sanchez2012,Scheffer2009}. Additionally, as the bifurcating mode gets closer to the imaginary axis, the centre manifold theorem \cite{Kuznetsov1998} states that the dynamics of the system can be reduced to a low-order (2-dimensional in the case of Hopf bifurcation) invariant manifold. Essentially, this means that the system dynamics increasingly resemble the dynamics associated with the single bifurcating mode.
	
	Consider the ODE system of (\ref{eq:ODE}) linearised around an operating point $\boldsymbol{x_0}$ and subject to ambient stochastic forcing which gives the linear stochastic differential equation (SDE) \cite{Ghanavati2016, Chen2019}
	\begin{equation}
		\label{eq:SDE}
		\frac{d\Delta\boldsymbol{x}}{dt} = \boldsymbol{A}\Delta\boldsymbol{x} + \boldsymbol{B}\frac{d\boldsymbol{W}}{dt},
	\end{equation}
	\noindent where $\boldsymbol{W}$ is a vector of Wiener processes, whose derivative, $\boldsymbol{\xi} = d\boldsymbol{W}/dt$, amounts to white noise \cite{Milano2013}, $\boldsymbol{A}$ and $\boldsymbol{B}$ are the state and input matrices (at $\boldsymbol{x_0}$), respectively, and $\Delta$ denotes a small deviation.
	
	The stationary covariance matrix of $\Delta\boldsymbol{x}$, defined as $\boldsymbol{\Sigma}=\mathbb{E}\left[\Delta\boldsymbol{x}\Delta\boldsymbol{x}^T\right]$, satisfies the Lyapunov equation \cite{Ghanavati2016}
	\begin{equation}
		\label{eq:Lyap}
		\boldsymbol{A}\boldsymbol{\Sigma} + \boldsymbol{\Sigma}\boldsymbol{A}^T = - \boldsymbol{B}\boldsymbol{B}^T,
	\end{equation}
	\noindent which can be interpreted as a balance between the dissipation of variance by the dynamics of the system ($\boldsymbol{A}$) and the variance injected by the stochastic perturbations ($\boldsymbol{B}\boldsymbol{B}^T$).
	
	To understand the impact that a Hopf bifurcation has on the variance, we can first consider the conversion to modal coordinates \cite{Kundur} as per $\Delta\boldsymbol{z}=\boldsymbol{\Phi}^{-1}\Delta\boldsymbol{x}$,
	where ${\boldsymbol{A}=\boldsymbol{\Phi}\boldsymbol{\Lambda}\boldsymbol{\Phi}^{-1}}$, with $\boldsymbol{\Lambda}$ being the diagonal matrix of the eigenvalues, \{$\lambda_1, \lambda_2, \cdots, \lambda_N $\}, with corresponding right and left eigenvectors in the columns of $\boldsymbol{\Phi}$ and rows of $\boldsymbol{\Phi}^{-1}$, respectively. 
	The covariance matrix in modal coordinates, ${\boldsymbol{\Sigma}_z=\mathbb{E}\left[\Delta \boldsymbol{z} \Delta \boldsymbol{z}^\text{H} \right]}$, then satisfies the Lyapunov equation
	\begin{equation}
		\boldsymbol{\Lambda}\boldsymbol{\Sigma}_z + \boldsymbol{\Sigma}_z\boldsymbol{\Lambda}^{\text{H}} = -\boldsymbol{Q}_z, \quad \boldsymbol{Q}_z = (\boldsymbol{\Phi}^{-1} \boldsymbol{B})(\boldsymbol{\Phi}^{-1} \boldsymbol{B})^{\text{H}},
	\end{equation}
	\noindent where $\boldsymbol{\Phi}^{-1}\boldsymbol{B}$ is the input matrix converted to modal coordinates.
	The diagonal entries of $\boldsymbol{Q}_z$ are real and positive due to being sums of squared magnitudes over the noise inputs (see Section \ref{sec:detect} for more information).
	
	Since $\boldsymbol{\Lambda}$ is diagonal, the Lyapunov equation for any two eigenvalues, denoted $i$ and $k$, is found to be
	\begin{equation}
		\lambda_i \Sigma_{z,ik} + \Sigma_{z,ik} \lambda_k^* = -Q_{z,ik},
	\end{equation}
	\noindent where $^*$ denotes the complex conjugate, and rearranging gives
	\begin{equation}
		\Sigma_{z,ik} = \frac{-Q_{z,ik}}{\lambda_i+\lambda_k^*}.
	\end{equation}
	Therefore, focusing on the mode that undergoes the Hopf bifurcation, constituted by a complex conjugate pair of eigenvalues denoted $\lambda_b=\sigma_b+j\omega_b$ and $\lambda_{b^*}=\lambda_b^*$, the covariance matrix entries are given by
	\begin{equation}
		\label{eq:cov_matrix_bif}
		\begin{bmatrix}
			\Sigma_{z,bb} & \Sigma_{z,bb^*} \\
			\Sigma_{z,b^*b} & \Sigma_{z,b^*b^*}
		\end{bmatrix} = \begin{bmatrix}
			\frac{Q_{z,bb}}{2\left|\sigma_b\right|} & \frac{-Q_{z,bb^*}}{2\lambda_b} \\
			\frac{-Q_{z,b^*b}}{2\lambda_{b^*}} & \frac{Q_{z,b^*b^*}}{2\left|\sigma_b\right|}
		\end{bmatrix}
	\end{equation}
	\noindent with $\sigma_b<0$ before the bifurcation, and since row $b$ of $\boldsymbol{\Phi}^{-1}\boldsymbol{B}$ is the complex conjugate of row $b^*$, $Q_{z,bb}=Q_{z,b^*b^*}$.
	The diagonal entries (variances of modal states) can be seen to scale with $1/\left|\sigma_b\right|$, which tends to infinity as $\sigma_b \rightarrow 0^-$ with a hyperbolic characteristic, while the denominators of the off-diagonal terms tend to $\pm 2j\omega_b$, meaning they are bounded, and therefore become increasingly negligible in comparison. An important consequence is that the unbounded increase in the variance of the modal states (i.e., the statistical indicator of CSD) is related only to $\sigma_b$ and will therefore be present regardless of both $\omega_b$ and the underlying mechanism of the oscillation, as characterised by the eigenvectors and participation factors \cite{Kundur}.
	
	\subsubsection{Visibility of a Mode in Ambient Conditions}
	\label{sec:detect}
	There are three key concepts that dictate the potential to detect, and therefore predict the onset of, instability of an oscillation under ambient conditions: excitation (or modal controllability), modal observability, and the level of measurement noise. This ultimately can be condensed into the concept of the modal signal-to-noise ratio (SNR) which in the context of CSD indicators relates to the contribution of the mode to the measured signal variance. 
	
	The derivation in Section \ref{sec:CSD} considers the modal states, which cannot be measured directly. Therefore, to understand how their growth in variance translates to the measured signals, we must consider the conversion from modal states to outputs. The measurements are given by $\Delta \boldsymbol{y} = \boldsymbol{C}\Delta\boldsymbol{x} + \boldsymbol{D}\boldsymbol{\xi} = \boldsymbol{C} \boldsymbol{\Phi}\Delta\boldsymbol{z} + \boldsymbol{D}\boldsymbol{\xi}$, where $\boldsymbol{C}$ and $\boldsymbol{D}$ are the output and feed-forward matrices corresponding to (\ref{eq:SDE}). The part of measurement $m$ driven by the modal states, $\Delta y_{m,z} = (\boldsymbol{C}\boldsymbol{\Phi}\Delta\boldsymbol{z})_m$, has variance
	\begin{equation}
		\mathrm{var}(\Delta y_{m,z}) = \sum_{i}\sum_{k} o_{mi}\,\Sigma_{z,ik}\,o_{mk}^{*},
	\end{equation}
	\noindent where $o_{mi}=(\boldsymbol{C}\boldsymbol{\Phi})_{mi}$ is the modal observability of mode $i$ in measurement $m$. As per (\ref{eq:cov_matrix_bif}), the two diagonal entries associated with the bifurcating mode grow unbounded as $\sigma_b \rightarrow 0^-$, and since $o_{mb^*} = o_{mb}^*$ and $\Sigma_{z,b^*b^*} = \Sigma_{z,bb}$, they contribute equally. Therefore, the variance of the measured signal, $\Delta\tilde{y}_m = \Delta y_m + \epsilon_m$, where $\epsilon_m$ is the additive measurement noise, becomes
	\begin{equation}
		\label{eq:detect}
		\mathrm{var}(\Delta\tilde{y}_m) = \frac{|o_{mb}|^2\,Q_{z,bb}}{|\sigma_b|} + \gamma_{m,\text{else}} + \sigma_n^2,
	\end{equation}
	\noindent where $\gamma_{m,\text{else}}$ includes the contributions from the off-diagonal terms of the bifurcating mode, in addition to all of the remaining entries of $\boldsymbol{\Sigma}_z$, and the terms arising from $\boldsymbol{D}\boldsymbol{\xi}$. These stay bounded, given band-limited forcing and provided no other mode simultaneously approaches the imaginary axis. Meanwhile, $\sigma_n^2$ is the variance of the measurement noise (Section~\ref{sec:signalproc}).
	
	\textit{Excitation:} $Q_{z,bb}$ provides a measure of how strongly the stochastic perturbations excite the bifurcating mode. Each independent perturbation (e.g., the active and reactive power of each load) excites the mode according to its modal controllability, given by the corresponding entry of $\boldsymbol{\Phi}^{-1}\boldsymbol{B}$, and $Q_{z,bb}$ is the sum of the squared magnitudes of these contributions. 
	Strictly, (\ref{eq:SDE}) assumes white forcing, while for forcing whose spectrum is non-uniform, it is the spectral content around $\omega_b$ that matters. 
    Stochastic load models in the literature are typically considered for lower frequency phenomena. The fluctuations of transmission-level aggregated loads are attenuated at higher frequencies due to averaging and the low-pass nature of the power system. Therefore, we expect that SSOs are less excited than lower frequency modes, 
    reducing the effectiveness of ambient measurement-based early warning systems. 
    See Section \ref{sec:CS:noisy_load} for more information on the stochastic load models used in this paper.
	
	\textit{Observability:} As noted in previous works from the voltage and electromechanical stability perspectives \cite{Ghanavati2014_2,Chevalier2016}, the modal observability of the bifurcating mode is key in understanding which measurement signals will best show the indicators of CSD for the specific mechanism of instability. Since $o_{mb}$ is complex for an oscillatory mode, its angle, $\theta_m = \angle o_{mb}$, additionally sets the phase with which the oscillation appears on measurement $m$. This is exploited by the lagged covariance metric in Section \ref{sec:lagged_cov}.
	
	\textit{Measurement noise:} For the indicators of CSD to be observed, the first term in (\ref{eq:detect}), which grows with $1/\left| \sigma_b \right|$, must become large relative to $\gamma_{m,\text{else}} + \sigma_n^2$. If the excitation or observability is limited, or the measurement noise is large, this term can be dwarfed, delaying the early warning.

	\subsection{Signal Pre-Processing}
	\label{sec:signalproc}
	
	For CSD-based early warning indicators, we are interested in the statistical metrics associated with the stochastic fluctuations around the equilibrium point. Considering the equilibrium point will not be static in practice (e.g., due to variations of dispatch, demand, and network topology), we must first de-trend the signals in order to isolate the stochastic variations only. For such de-trending, we consider a backward-looking window (Section~\ref{sec:ind_imp}) and apply a first-order Savitzky-Golay filter (linear regression) to extract the slow trend (evaluated at the current sample) which is then subtracted from the signal to recover only the stochastic fluctuations
    \cite{Chevalier2019}. 
	
	Furthermore, phasor measurement units (PMUs) are subject to measurement noise. Therefore, we apply additive white Gaussian noise to each measurement signal. From \cite{Brown2016}, PMU noise typically exhibits an SNR of approximately $45~\text{dB}$ which is in the region of $\sigma_n \approx 0.5\%$ where $\sigma_n$ is the standard deviation, with $\text{mean} = 0$. For simplicity, we set the noise to $\sigma_n = 0.005~\text{pu}$, unless stated otherwise such as when testing multiple levels of measurement noise to evaluate the robustness of a given metric.

	\subsection{Statistical Indicators}
	\label{sec:indicators}
	
	In this subsection, we discuss the calculation, benefits, and drawbacks of the early warning signals studied in this paper. Variance and autocorrelation are chosen as the classical CSD indicators, however, they may be sensitive to measurement noise. To address this, covariance-based indicators are considered due to noise robustness, but these still require careful choice of measurement signals. Finally, the largest eigenvalue of the covariance matrix is considered as it removes the need to choose specific measurements to monitor by inherently capturing the direction of maximum variance.
	
	\subsubsection{Variance \& Autocorrelation} \label{sec:meth:varautocorr}
	For a given vector $X$, representing in this case a de-trended measurement signal, for the time window being evaluated, the variance can be calculated as per
	\begin{equation}
		\label{eq:var}
		\mathrm{var}(X) = \frac{\sum_{i=1}^{N_{s}} (X_i - \bar{X})^2}{N_{s}}
	\end{equation}
	\noindent where $X_i$ is the $i^{\text{th}}$ element of $X$, $\bar{X}$ is the vector mean, and $N_{s}$ is the number of samples within the evaluation window.
	
	The autocorrelation can be calculated using
	\begin{equation}
		R_X(k) = \frac{\sum_{i=k+1}^{N_s}( X_i - \bar{X})(X_{i-k} - \bar{X} ) }{\sum_{i=1}^{N_s} ( X_i - \bar{X})^2}
	\end{equation}
	\noindent where $k$ is the chosen lag. We consider a lag of 1 (sample) as per prior CSD literature \cite{Scheffer2009,Cotilla-Sanchez2012}. However, note that the choice of time (or sample) lag can affect the results \cite{Ghanavati2014}.
	
	As indicated in (\ref{eq:detect}), additive measurement noise that is uncorrelated with the underlying signal adds $\sigma_n^2$ to the measured variance \cite{Ghanavati2016}, and therefore a sufficient SNR is required for the changes in the variance of the clean signal to be observed over the variance contributed by the noise. 
	
	The introduction of measurement noise also reduces the lag-1 autocorrelation (towards zero for smaller values of SNR) when far from the bifurcation \cite{Ghanavati2016}. This is due to the fact that the white Gaussian noise
	is uncorrelated in time, while it adds to the variance in the denominator of the autocorrelation.
	
	\subsubsection{Covariance}
	\label{sec:meth:cov}
	The covariance between two vectors (measurement signals) $X$ and $Y$ is calculated with
	\begin{equation}
		\label{eq:covar}
		C_{X,Y} = \frac{\sum_{i=1}^{N_s}(X_i - \bar{X})(Y_i - \bar{Y})}{N_s}.
	\end{equation}
	
	When compared to variance, the covariance is less sensitive to measurement noise. This is because the noise is uncorrelated between the two measurement channels being compared \cite{Medeiros2015}.
	
	Splitting each of two measurements, $X_1(t)$ and $X_2(t)$, into their signal and noise parts (denoted by the subscripts $s$ and $n$, respectively), their covariance becomes
	\begin{equation}
		\begin{split}
			C_{1,2} &= \text{cov}(X_1(t), X_2(t)) \\
			&= \text{cov}(X_{1,s}(t), X_{2,s}(t)) + \text{cov}(X_{1,n}(t), X_{2,n}(t)) \\
			&\quad + \text{cov}(X_{1,s}(t), X_{2,n}(t)) + \text{cov}(X_{1,n}(t), X_{2,s}(t))
		\end{split}
	\end{equation}
	\noindent where $\text{cov}(X_{1,n}(t), X_{2,n}(t))$, $\text{cov}(X_{1,s}(t), X_{2,n}(t))$, and $\text{cov}(X_{1,n}(t), X_{2,s}(t))$ are all zero (in expectation), since they represent uncorrelated signals. Therefore, the influence of the noise can be theoretically removed.
	
	Note, typical normalisations such as Pearson's coefficient lose this robustness to noise, since the denominator depends on the variance \cite{Ghanavati2016}, (this is essentially the mechanism that brings the autocorrelation towards zero as discussed in Section \ref{sec:meth:varautocorr}).
	
	\subsubsection{Lagged covariance and its variance}
	\label{sec:lagged_cov}
	
	As discussed in Section~\ref{sec:CSD}, close to the bifurcation the system dynamics become increasingly dominated by the bifurcating mode. Therefore, the measured signals increasingly resemble the corresponding mode shape \cite{Scheffer2009}.
	This allows us to extract another statistical early warning indicator based on the observed patterns in the time-series of lagged covariance between any two measurements.
	
	We can consider that the modal observability is a complex number for oscillatory phenomena, whose angle relates to the phase-lag of how the oscillation appears on the measurement signal. Therefore, if the covariance is taken between one signal and the other signal with a certain time-lag, the phase of the observations of the oscillation can align, and intermediate lag values will result in intermediate values in a sinusoidal pattern. In particular, by following the procedure of the Natural Excitation Technique (NExT) \cite{James1995} derivation but focusing on a single dominant oscillatory mode, we can obtain an expression for the lagged covariance between any two measurement channels in a white Gaussian stochastically-forced linear time invariant system, ultimately revealing that the covariance is proportional to the cosine of the time lag and the difference between the mode shape angles of the two measurements, i.e.,
	\begin{equation}
		C_{n,m}(\tau) \propto e^{\sigma_b \tau} \cos(\omega_b \tau + \theta_n - \theta_m)
	\end{equation}
	\noindent where $\sigma_b$ and $\omega_b$ are the real and imaginary parts of the complex conjugate pair of eigenvalues (and with $\sigma_b \rightarrow 0$ as we near the bifurcation, $e^{\sigma_b \tau} \rightarrow 1$). $\tau$ is the chosen time lag, and $\theta_n$ and $\theta_m$ are the angles of the modal observability of the bifurcating mode on the chosen measurement channels. If we consider $\theta_n$ and $\theta_m$ constant, the lagged covariance will resemble a sinusoidal pattern as we vary $\tau$. 
    Therefore, this sinusoidal relation will become increasingly recognisable with a ``fanning out'' pattern as we approach the bifurcation. We leverage this to derive another early warning signal in the form of the variance of the lagged covariance.
	
	\subsubsection{Largest eigenvalue of covariance matrix}
	\label{sec:meth:eigcov}

	The covariance matrix is built with the variances of the measurement signals from (\ref{eq:var}) in the diagonals and the covariances from (\ref{eq:covar}) in the off-diagonals.
	
	The increase of the largest eigenvalue
    of the covariance matrix as a bifurcation approaches is theoretically explained in \cite{Chen2019}, and can be interpreted as an increase of variance in the direction of maximum variance, since it corresponds to the largest principal component.
	Essentially this provides a weighted combination of the measurements for extracting the most significant variation in the signals. As we approach the bifurcation, the most significant variance is in the direction of (the eigenvector of) the bifurcating mode \cite{Chen2019}, as its variance scales with $1/\left| \sigma_b\right|$, as described in Section \ref{sec:CSD}. 	
	
	\subsection{Proposed Early Warning Procedure}
	\label{sec:procedure}
	
	In this subsection, a threshold-based methodology is proposed for flagging oncoming oscillatory instability. In particular, the approach is considered here as a framework for evaluation and consistent quantitative comparison between different metrics.
	A heuristic threshold-based approach is adopted, with the early warning alerting when
	\begin{equation}
		|\eta(t) - \bar{\eta}| > K\,\mathrm{std}(\eta),
	\end{equation}
	\noindent where $\eta(t)$ is the chosen indicator, and $\bar{\eta}$ and $\mathrm{std}(\eta)$ are the corresponding mean and standard deviation at a baseline period, far from the bifurcation, however, in practice this may also come from a rolling window a set number of seconds prior to the analysis window. Meanwhile, $K$ is a gain that is chosen to ensure the threshold is sufficiently large with respect to the baseline standard deviation.
	
	To minimise false warnings due to a metric surpassing the threshold only very briefly, a criterion is set whereby the threshold must be exceeded for $N_w$ consecutive seconds. 
	
	Note, for online application, the values of $K$ and $N_w$ would require careful design \cite{Cotilla-Sanchez2012}. However, for the comparative purposes in this paper, it is more important to ensure that they are held constant across all tests (see Section~\ref{sec:ind_imp}).

	For each indicator, we report the time before the bifurcation that the early warning is flagged. However, since this is dependent on the ramp rate (Section \ref{sec:paramRamp}), we also report the damping ratio $\zeta_b$ of the bifurcating mode at that time.
	
	\section{Implementation and Case Studies}
	\label{sec:casestudies}
	This section explains the specific case studies that are performed, including the targeted SSO(s) being studied, the adopted power system model and converter controllers, and the specific conditions applied for the tests. The two SSOs studied and the corresponding participating controllers (determined through participation factor analysis) are:
	\begin{enumerate}
		\item Scenario 1: GFM converter-induced SSO ($\approx 21~\text{Hz}$) related to the inner voltage and current controllers.
		\item Scenario 2: GFL converter-induced SSO ($\approx 3.9~\text{Hz}$) related to active power control and phase-locked loop.
	\end{enumerate}

	\subsection{IEEE 9-Bus System}
	Both case studies are performed with the IEEE 9-bus benchmark system. The power system dynamic model is built using PowerSimulationsDynamics.jl (PSID) \cite{Lara2023} in the Julia programming language.
	We start with the default implementation from PowerSystemCaseBuilder.jl (parsed from PSS/e) \cite{powersystemcasebuilder} and replace two of the synchronous generators by a GFM and a GFL (at buses 2 and 3, respectively).
	The eigenvalue analysis is performed using PSID, while the time-domain numerical simulations are run using PSID in conjunction with the IDA solver from Sundials.jl \cite{Sundials}. IDA uses a variable time step, and we clamp the maximum possible value to $1~\text{ms}$. The recorded results are saved with a precision of $1~\text{ms}$. 

    The full modelling and analysis code can be found in \cite{benedetti2026analysis}.
	
	\subsection{Grid-Forming and Grid-Following Converter Control}
	\label{sec:gfmgfl}
	Both converters adopt an LCL output filter structure, and switching is represented by the averaged model. The full control structures and parameters are available in \cite{benedetti2026analysis}.
	
	The GFM control \cite{Benedetti2026PowerUp} consists of an active power-frequency and reactive power-voltage droop-based outer loop, and vector-based inner voltage and current controllers. Both inner controllers include decoupling and feed-forward terms. For scenario 1 (GFM SSO) only, we first slow the inner current controller of the GFM to bring the SSO closer to the imaginary axis. However, we do not push this to unrealistic values, with a resultant $5\%$ settling time of $4.5~\text{ms}$.
	
	The GFL control \cite{agustipaper} consists of proportional-integral (PI)-based active and reactive power controllers in the outer loop cascaded with an inner current controller. It also uses a synchronous reference frame phase-locked loop (SRF-PLL).

	\subsection{Ambient Load Fluctuations}
	\label{sec:CS:noisy_load}
	
	In this work, we take the standard PQ load model from PSID and add stochastic fluctuations of the active and reactive power around the set points. This can be expressed as
	\begin{align}
		P_l(t) &= P_0 + \sigma_l P_0\xi_P(t)\\
		Q_l(t) &= Q_0 + \sigma_l Q_0\xi_Q(t)
	\end{align}
	\noindent where $P_l(t)$ and $Q_l(t)$ are the active and reactive power of the load at time $t$ and $\xi_P(t)$ and $\xi_Q(t)$ are band-limited (flat spectrum from $1~\text{Hz}$ to $50~\text{Hz}$) Gaussian noise with the mean set to zero and variance of one. The noise is scaled by $\sigma_l \times P_0$ or $\sigma_l \times Q_0$. Note, the random processes are created independently for the active and reactive powers, and across different loads. The band-limited noise is created prior to the simulation, using the spectral representation method \cite{Hu1997}, with discrete steps of $1~\text{ms}$ (and linear interpolation between them) and saved to a look-up table to be queried during the simulation. 
	
	The level of the stochastic fluctuations is set by $\sigma_l$, which represents the standard deviation as a fraction of the nominal powers. A range of values for $\sigma_l$ can be found in the literature, including \cite{Linaro2023} and \cite{Bizzarri2024} which use $0.5\%$ and $5\%$ respectively.
	
	As discussed in Section \ref{sec:detect}, SSOs may be less excited by ambient stochastic perturbations in power systems when compared to lower frequency modes.
	To the best of our knowledge, no study has been completed for the characterisation of the ambient spectral density in the sub-synchronous frequency range across different measurement signals in modern converter-rich power systems. Therefore, we err on the side of caution and consider the lower level seen in the literature of $\sigma_l = 0.5\%$, but we also investigate further reduced excitation levels of $\sigma_l = 0.1\%$ and $\sigma_l = 0.05\%$. For analyses where only a single stochastic excitation level is considered, we use the intermediate value of $\sigma_l = 0.1\%$.
	
	\subsection{Parameter Ramps}
	\label{sec:paramRamp}

    The GFM and GFL SSO instabilities that are being studied in this work are a result of strong and weak grid instability, respectively.
	Therefore, to emulate changing grid strength, from the perspective of the converter of interest, we change the impedance of the corresponding transformer until the Hopf bifurcation occurs and the SSO instability emerges. In practice, the effective grid strength seen by the converters may vary due to network topology changes, connection and disconnection of generators, dispatch and operating point changes, amongst other factors. However, the choice of parameter for these tests is somewhat arbitrary since, as discussed in Section \ref{sec:CSD}, the signs of CSD are dependent only on the real part of the eigenvalue, and not the destabilising mechanism. 

    After checking the bifurcation point manually with the system eigenvalues, we define a parameter ramp for the time-domain simulations, starting at $20~\text{s}$ and ending at $40~\text{s}$ with discrete changes in increments of $10~\text{ms}$, as shown in Table~\ref{tab:ramps}. 
    The Hopf bifurcation occurs at $\approx 38.6~\text{s}$ and $\approx 38.5~\text{s}$ for scenarios 1 and 2, respectively. 
	\renewcommand{\arraystretch}{1.1}
	\begin{table}[hbtp]
		\centering
		\caption{\textsc{Parameter Ramps in the Time-Domain Simulations}}
		\begin{tabularx}{\columnwidth}{
				>{\centering\arraybackslash\hsize=0.65\hsize}X |
				>{\centering\arraybackslash\hsize=1.5\hsize}X |
				>{\centering\arraybackslash\hsize=0.85\hsize}X
			}
			\hline
			\textbf{Case Study} & \textbf{Transformer Impedance Ramp} & \textbf{Bifurcation Point} \\
			\hline
			\arrayrulecolor{softgray}
			Scenario 1 (GFM SSO) & $0.0625~\text{pu}$ to $0.04125~\text{pu}$  & $\approx 0.0427~\text{pu}$ \\
			\hline
			Scenario 2 (GFL SSO) & $0.0586~\text{pu}$ to $0.2344~\text{pu}$  & $\approx 0.2212~\text{pu}$ \\
			\hline
		\end{tabularx}
		\label{tab:ramps}
	\end{table}
    
    The simulations are run 10 times with different randomisation seeds to account for the stochasticity of the load perturbations, with $\sigma_l=0.1\%$, and with the same realisation of the PMU noise. 
    The early warning for the variance indicator (Sections~\ref{sec:meth:varautocorr} \& ~\ref{sec:procedure}) is checked and the median run is used for the remaining tests. Note, the ramp is the same for every run, so the Hopf bifurcation points do not change.

    \subsection{Early Warning Indicator Settings}
    \label{sec:ind_imp}
    The de-trending and all indicators (Sections~\ref{sec:signalproc}~\&~\ref{sec:indicators}) use a backward-looking window of $2~\text{s}$, as a trade-off between statistical robustness and responsiveness to the changing damping of oscillations \cite{Cotilla-Sanchez2012}. 
    
    For the early warning procedure (Section~\ref{sec:procedure}), the baseline is the first $20~\text{s}$ of each simulation, during which no parameters are changing, and $K = 5$ and $N_w = 0.1~\text{s}$. 
    
    The largest eigenvalue of the covariance matrix (Section~\ref{sec:meth:eigcov}) is computed using the \texttt{eigen} function of Julia's LinearAlgebra standard library, requesting only the largest eigenvalue.

	\section{Results}
	\label{sec:results}

    This section first displays the onset of the SSO instability in the time-domain. Scenario 1 is then used to demonstrate CSD from the perspective of the variance and autocorrelation. The impact of measurement noise, stochastic excitation, and measurement choice is considered. Scenario 2 highlights a case in which the SSO is poorly visible on ambient measurements. The noise-robust covariance-based indicators are then exemplified, before the quantitative comparison between the evaluated indicators is summarised. Finally, the computational cost is discussed.  
	
\begin{figure}[hbtp]
		\centering
		\begin{subfigure}[b]{ \columnwidth}
			\centering
			\includegraphics[width=\columnwidth,trim=0 0 0 0, clip]{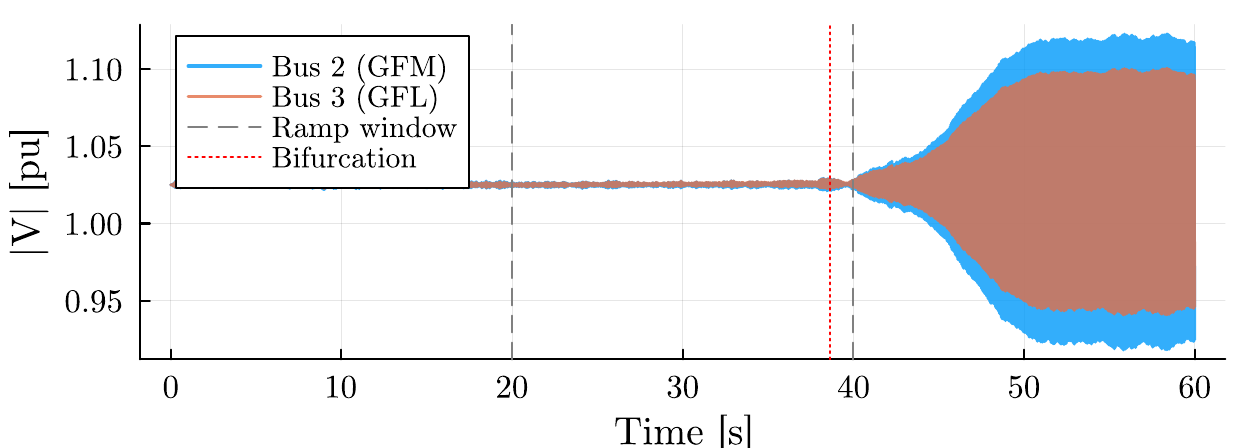}
			\vspace{-6mm}
			\caption{}
			\label{fig:GFM_td}
		\end{subfigure}
		\begin{subfigure}[b]{ \columnwidth}
			\centering
			\includegraphics[width=\columnwidth,trim=0 0 0 0, clip]{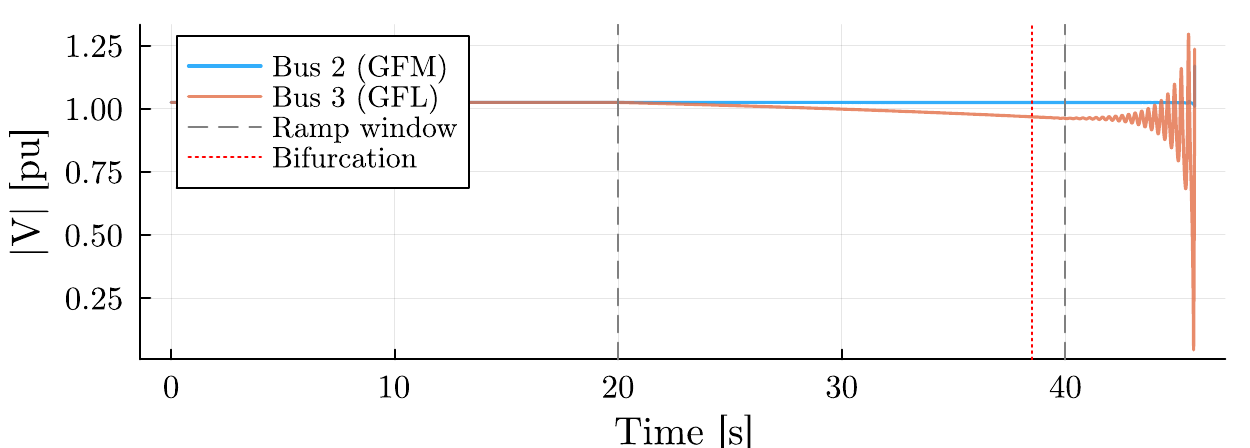}
			\vspace{-6mm}
			\caption{}
			\label{fig:GFL_td}
		\end{subfigure}
		\caption{Example time-domain simulation displaying the voltage magnitudes at buses 2 and 3 for (a) scenario 1 (GFM SSO) and (b) scenario 2 (GFL SSO), with ${\sigma_{l}=0.05\%}$. 
		}
		\label{fig:td_example}
	\end{figure}

	For both scenarios, an example of the time-domain simulation is displayed in Fig. \ref{fig:td_example}, with stochastic load perturbations set to $\sigma_{l}=0.05\%$. It can be observed that, following the Hopf bifurcation in scenario 1 (GFM SSO, Fig.~\ref{fig:GFM_td}), the voltage begins to oscillate at a fixed amplitude,
    while for scenario 2 (GFL SSO, Fig.~\ref{fig:GFL_td}), the oscillations continue to increase until the simulation fails to converge. 
    Also, the GFL-induced SSO appears to be much more localised with large oscillations on bus 3 but no observable oscillations at bus 2.
	
	Unless stated otherwise, for the remaining results in this section, the stochastic forcing of the loads is set to the intermediate value of ${\sigma_{l}=0.1\%}$, and the PMU measurement noise is considered to be ${\sigma_{n}=0.005~\text{pu}}$, as discussed in Section \ref{sec:signalproc}.
    When studying the early warning signals, we only consider (and plot) the time up to the Hopf bifurcations, as outlined in Section~\ref{sec:paramRamp}.

	\subsection{Variance and Autocorrelation and the Impact of Measurement Noise and Stochastic Forcing of the Loads}
	\label{sec:var_autocorr}
	
	Variance and autocorrelation are the classic indicators of CSD. Therefore, we look at these metrics for evidence of CSD prior to the onset of the GFM-induced SSO in scenario 1.
	
\begin{figure}[hbtp]
		\centering
		\begin{subfigure}[b]{ \columnwidth}
			\centering
			\includegraphics[width=\columnwidth,trim=0 0 0 0, clip]{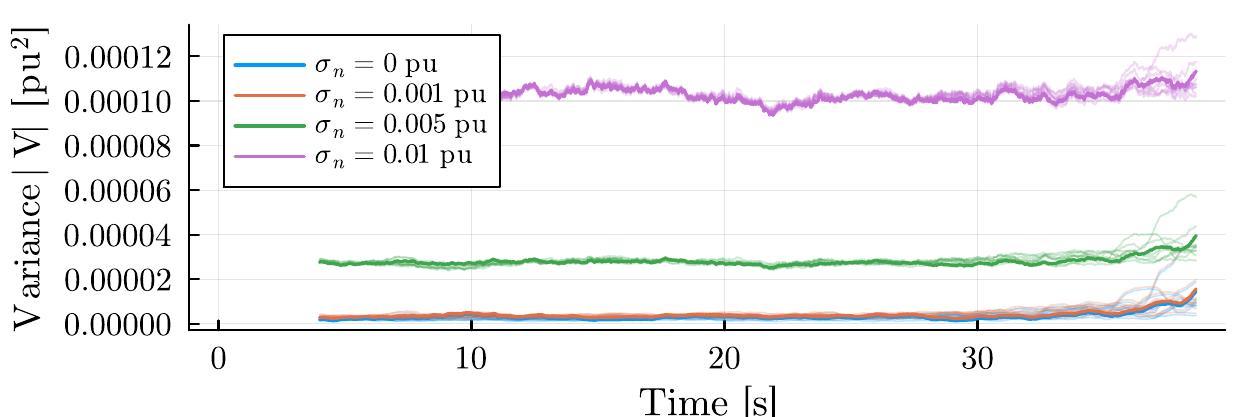}
			%		\vspace{-10mm}
			\caption{}
			\label{fig:var}
		\end{subfigure}
		\begin{subfigure}[b]{ \columnwidth}
			\centering
			\includegraphics[width=\columnwidth,trim=0 0 0 0, clip]{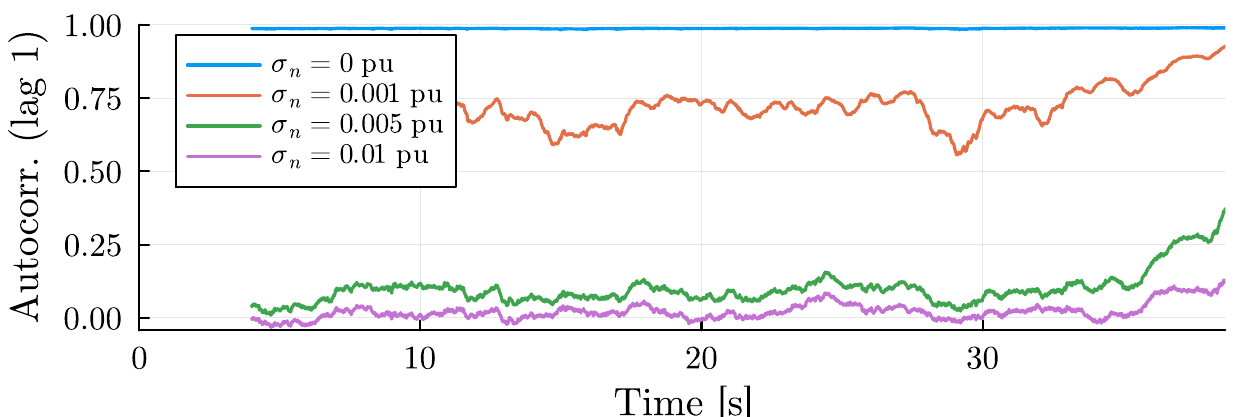}
			%		\vspace{-10mm}
			\caption{}
			\label{fig:autocorr}
		\end{subfigure}
		\caption{(a) Variance and (b) lag-1 autocorrelation of the voltage magnitude at bus 2 for the scenario 1 parameter ramp and with different levels of (additive) measurement noise. In (a), semi-transparent lines show the 10 stochastic runs and solid lines are the run with the median early warning (Section \ref{sec:paramRamp}), which is the run shown in (b).}
		\label{fig:var_autocorr}
		% \vspace{-5mm}
	\end{figure}

	Figs. \ref{fig:var} and \ref{fig:autocorr} display, during the parameter ramp, the variance and lag-1 autocorrelation respectively of the voltage magnitude at bus 2 (the GFM connection point), with different levels of additive measurement noise. In this case, CSD is observed as increased variance and autocorrelation while the parameter ramp progresses towards the bifurcation. 
	
	For the variance, increasing noise causes an offset, and can mitigate the increase seen by the CSD, as explained in Section \ref{sec:meth:varautocorr}.
    Across the 10 stochastic runs (Table~\ref{tab:seed_results}), the variance indicator flags early warning every time when $\sigma_n \leq 0.001~\text{pu}$, with a median $\zeta_b$ of $0.99\%$ ($5.6~\text{s}$ before the bifurcation) for $\sigma_n = 0$. When $\sigma_n = 0.005~\text{pu}$, early warning is not flagged in 3 of the runs (and the median $\zeta_b$ is only $0.47\%$, $2.7~\text{s}$ before the bifurcation), and when $\sigma_n = 0.01~\text{pu}$, it is flagged in only 1 run.
	
	As also explained in Section~\ref{sec:meth:varautocorr}, measurement noise reduces the lag-1 autocorrelation (towards zero for smaller values of SNR) when far from the bifurcation. This effect brings a trade-off for early warning; the autocorrelation being near zero when far from the bifurcation means that we observe a clear increase as the autocorrelation of the clean (de-trended) signal begins to dominate when the bifurcation approaches, however, too low of an SNR may hide this completely resulting in no early warning signal at all.
	
\begin{figure}[hbtp]
		\vspace{-2.5mm}
			\centering
			\includegraphics[width=\columnwidth,trim=0 0 0 0, clip]{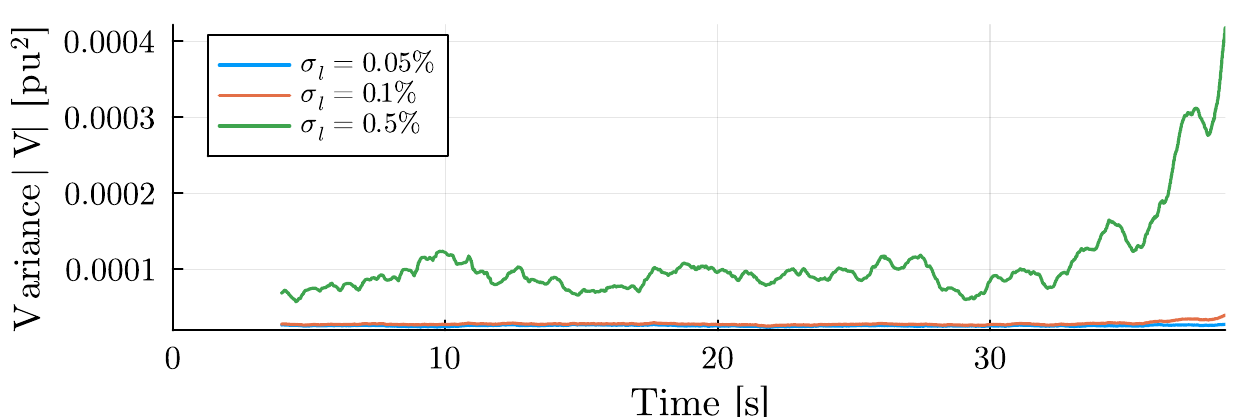}
			\caption{Variance of the voltage magnitude at bus 2 for the scenario 1 parameter ramp with different levels of stochastic forcing of the loads, $\sigma_l$.}
			\label{fig:var_stoch}
%			\vspace{-5mm}
		\end{figure}

	Fig.~\ref{fig:var_stoch} is the equivalent of Fig.~\ref{fig:var} but with increasing level of stochastic forcing of the loads, while the PMU noise is held at $0.005~\text{pu}$. As expected, we observe the inverse effect when compared to the increasing measurement noise, with the increase in variance clearly more visible with larger values of $\sigma_l$. This is due to the fact that the increasing stochastic forcing of the loads results in increased excitation of the SSO of interest, and therefore the SNR of the de-trended measurement signals increases (Section \ref{sec:detect}). In this case, no early warning is flagged when $\sigma_l = 0.05\%$, whereas it is raised at $\zeta_b = 0.46\%$ ($2.6~\text{s}$ before the bifurcation) for both $\sigma_l = 0.1\%$ and $\sigma_l = 0.5\%$.

	Ultimately, we confirm the presence of CSD during the onset of SSOs, even with stochastic forcing of the load as low as $\sigma_l = 0.1\%$ along with standard PMU measurement noise. However, the degradation of the early warning signals due to presence of measurement noise is still clear.
	Furthermore, it is still unclear just how much SSOs will be excited in ambient conditions (Section \ref{sec:detect}).
	
	\subsection{Modal Observability and Variance}
	
	While the previous subsection has investigated the impact of the stochastic forcing of the loads, and therefore the excitation (or modal controllability) of the bifurcating SSO, we must also consider the counterpart of modal observability. 
	
\begin{figure}[hbtp]
		\centering
		\begin{subfigure}[b]{ \columnwidth}
			\centering
			\includegraphics[width=\columnwidth,trim=0 0 0 0, clip]{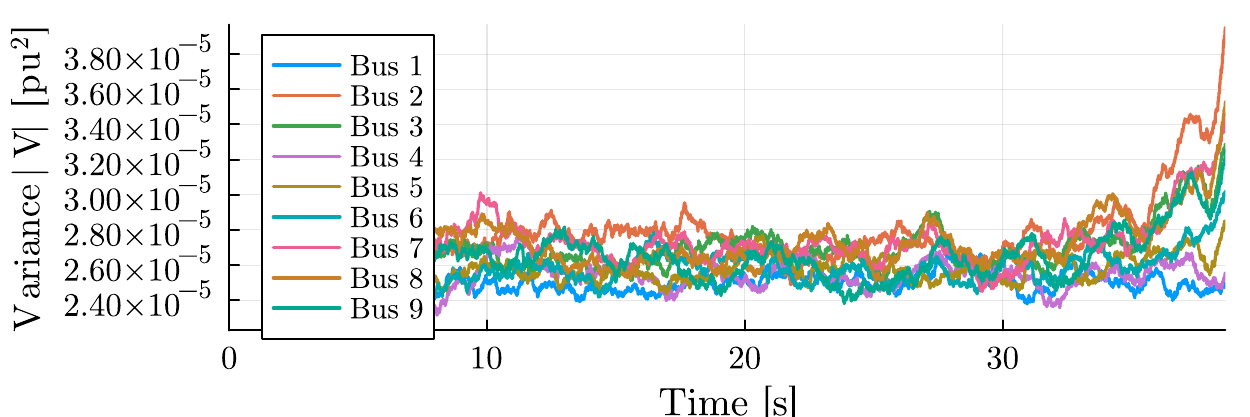}
			\caption{}
			\label{fig:Vm_all_buses}
		\end{subfigure}
		\begin{subfigure}[b]{ \columnwidth}
			\centering
			\includegraphics[width=\columnwidth,trim=0 0 0 0, clip]{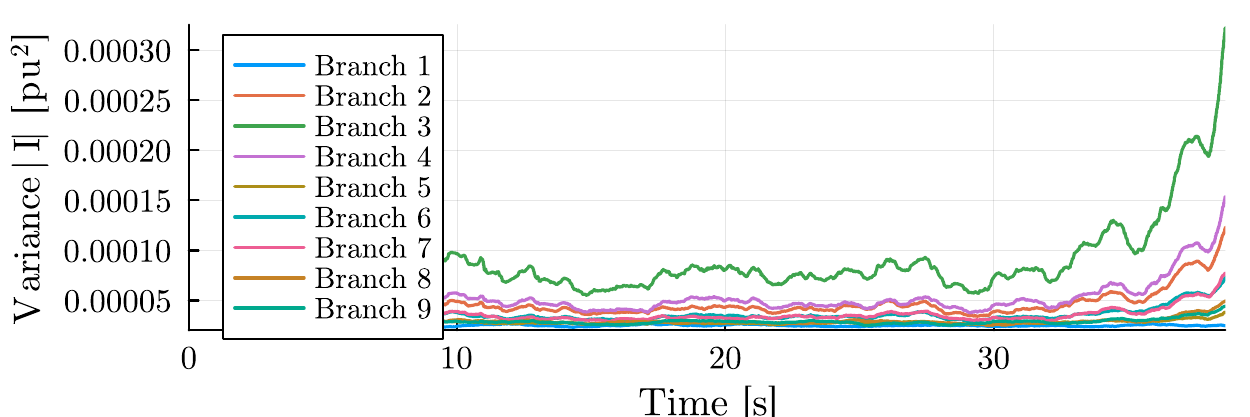}
			\caption{}
			\label{fig:Im_all_buses}
		\end{subfigure}
		\caption{Variance of magnitude of (a) voltage at all buses and (b) current through all branches for scenario 1 (GFM SSO).}
		\label{fig:all_buses}
	\end{figure}

	As explained from a theoretical perspective in Section~\ref{sec:detect}, the choice of measurement signal strongly affects the early warning capability of the SSO, as we can observe in Figs. \ref{fig:Vm_all_buses} and \ref{fig:Im_all_buses}, which display the voltage magnitudes of all buses and the current magnitudes through all branches, respectively. 
	We find that the feasibility for CSD indicators is indeed heavily dependent on the choice of measurement, with some signals showing limited or no early warning above the measurement noise, while others show strong evidence of CSD. The plots can be compared against Table \ref{tab:modal_obs} which reports the magnitude of the modal observability of the SSO (at the point of the bifurcation) on the voltage and current magnitudes. The relative magnitudes of the modal observabilities in Table \ref{tab:modal_obs} largely match the simulation results seen in Fig. \ref{fig:all_buses}. In particular, a clear example from the current magnitudes is the dominance of branch 3, followed by branch 4, and with minimum observability on the current magnitude through branch 1. 
	
	\renewcommand{\arraystretch}{1.1}
	\begin{table}[hbtp]
		\centering
		\caption{\textsc{Magnitude of the Modal Observability of Voltage and Current Magnitudes at the Bifurcation Point}}
		\begin{tabularx}{\columnwidth}{
				>{\centering\arraybackslash\hsize=1.0\hsize}X |
				>{\centering\arraybackslash\hsize=1.0\hsize}X | |
				>{\centering\arraybackslash\hsize=1.0\hsize}X |
				>{\centering\arraybackslash\hsize=1.0\hsize}X
			}
			\hline
			\textbf{Voltage Magnitude} & \textbf{Modal Observability} & \textbf{Current Magnitude} & \textbf{Modal Observability} \\
			\hline
			\arrayrulecolor{softgray}
			Bus 1 & 0.05284 & Branch 1 & 0.12357 \\
			\hline
			Bus 2 & 0.95859 & Branch 2 & 2.57894 \\
			\hline
			Bus 3 & 0.74291 & Branch 3 & 4.36323 \\
			\hline
			Bus 4 & 0.29718 & Branch 4 & 2.86283 \\
			\hline
			Bus 5 & 0.51495 & Branch 5 & 0.88500 \\
			\hline
			Bus 6 & 0.46609 & Branch 6 & 1.75124 \\
			\hline
			Bus 7 & 0.86189 & Branch 7 & 1.85218 \\
			\hline
			Bus 8 & 0.82955 & Branch 8 & 1.23014 \\
			\hline
			Bus 9 & 0.72778 & Branch 9 & 1.13330 \\
			\hline
		\end{tabularx}
		\label{tab:modal_obs}
	\end{table}

    	\subsection{Poorly Visible Grid-Following Converter-Induced SSO}
	\label{sec:GFLresults}
	
\begin{figure}[hbtp]
    	\centering
    	\includegraphics[width=\columnwidth,trim=0 0 0 0, clip]{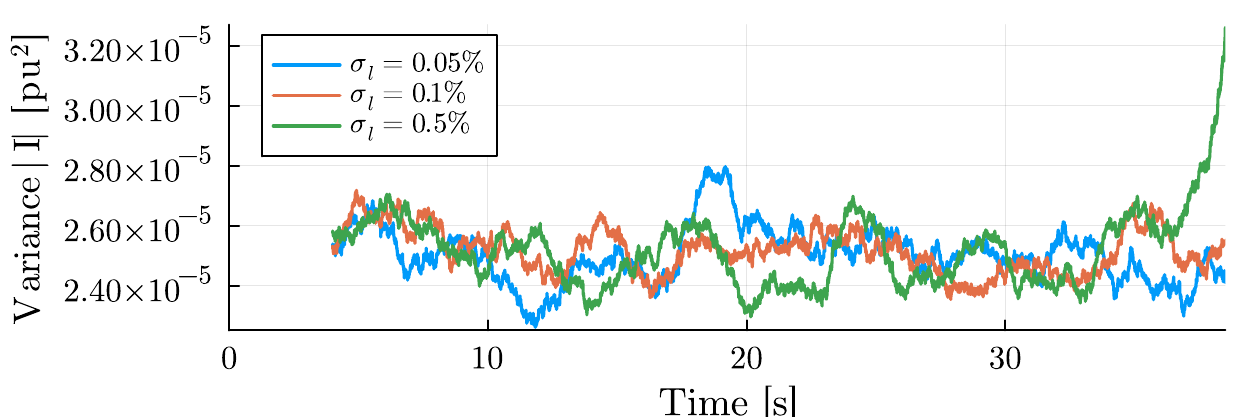}
    	%		\vspace{-10mm}
    	\caption{Variance of the current magnitude through branch 1 for scenario 2 (GFL SSO) with different levels of stochastic forcing of the loads, $\sigma_l$.}
    	\label{fig:var_gfl_vm}
    \end{figure}

	This subsection investigates a case in which the onset of an SSO is poorly visible in ambient conditions, from the perspective of scenario  2 (Section \ref{sec:casestudies}).
    The variance is shown for the current magnitude through branch 1 (the GFL transformer) in Fig. \mbox{\ref{fig:var_gfl_vm}}, for the three levels of stochastic excitation. This is the measurement on which the SSO is most observable.
	For $\sigma_l\leq0.1\%$, no signs of CSD can be seen, which, from the perspective of the description in Section~\ref{sec:detect}, means the contribution of the SSO to the variance does not rise above the measurement noise. Even for $\sigma_l=0.5\%$, the variance only increases just before the bifurcation, flagging early warning at $\zeta_b=0.13\%$. 

	Although not displayed for brevity, no early warning is flagged by the variance of any other current magnitude or voltage measurement, or by the largest eigenvalue of the covariance matrix, for any level of stochastic excitation. 
	
	\subsection{Noise-Robust Covariance-Based Indicators}
	
	With the uncertainty in the levels of stochastic excitation of power system SSOs, variance and autocorrelation may be limited for early warning (this is further evidenced with the poorly visible SSO in Section \ref{sec:GFLresults}). A more robust alternative is to use covariance-based indicators \cite{Medeiros2015}, which are less sensitive to measurement noise (Section~\ref{sec:meth:cov}).
	
\begin{figure}[hbtp]
		\vspace{-2.5mm}
		\centering
			\centering
			\includegraphics[width=\columnwidth,trim=0 0 0 0, clip]{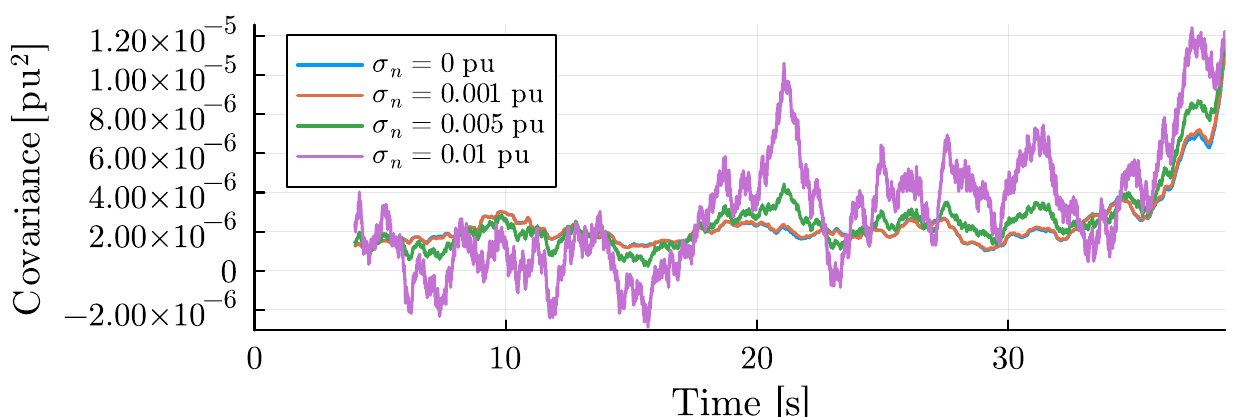}
		\caption{Covariance between the voltage magnitudes at buses 2 and 3 for scenario 1 (GFM SSO).}
		\label{fig:covar_noise}
		\vspace{-5mm}
	\end{figure}

	Fig. \ref{fig:covar_noise} confirms the robustness to noise and the early warning capabilities of the covariance between the voltage magnitudes at buses 2 and 3 in this scenario. With $\sigma_n=0.005~\text{pu}$, a correct early warning is flagged in 8 of the 10 runs, with the median damping ratio at warning of $\zeta_b=0.71\%$ ($4.0~\text{s}$ before the bifurcation). This can be compared to the variance result which flagged in 7 out of 10 runs with median $\zeta_b=0.47\%$. For the remaining 2 runs, the early warning is given within $1~\text{s}$ of the start of the ramp. These are false warnings, resulting from a chance correlation between the PMU noise on the two measurement signals, before any signs of CSD become visible. The robustness to noise is further evidenced when $\sigma_n=0.01~\text{pu}$, for which the covariance flags correct early warning in 5 runs (with further false warnings in the same 2 runs), compared to only 1 for the variance (Table \ref{tab:seed_results}). 
	
	\begin{figure}[hbtp]
		\centering
		\begin{subfigure}[b]{ \columnwidth}
			\centering
			\includegraphics[width=\columnwidth,trim=0 0 0 0, clip]{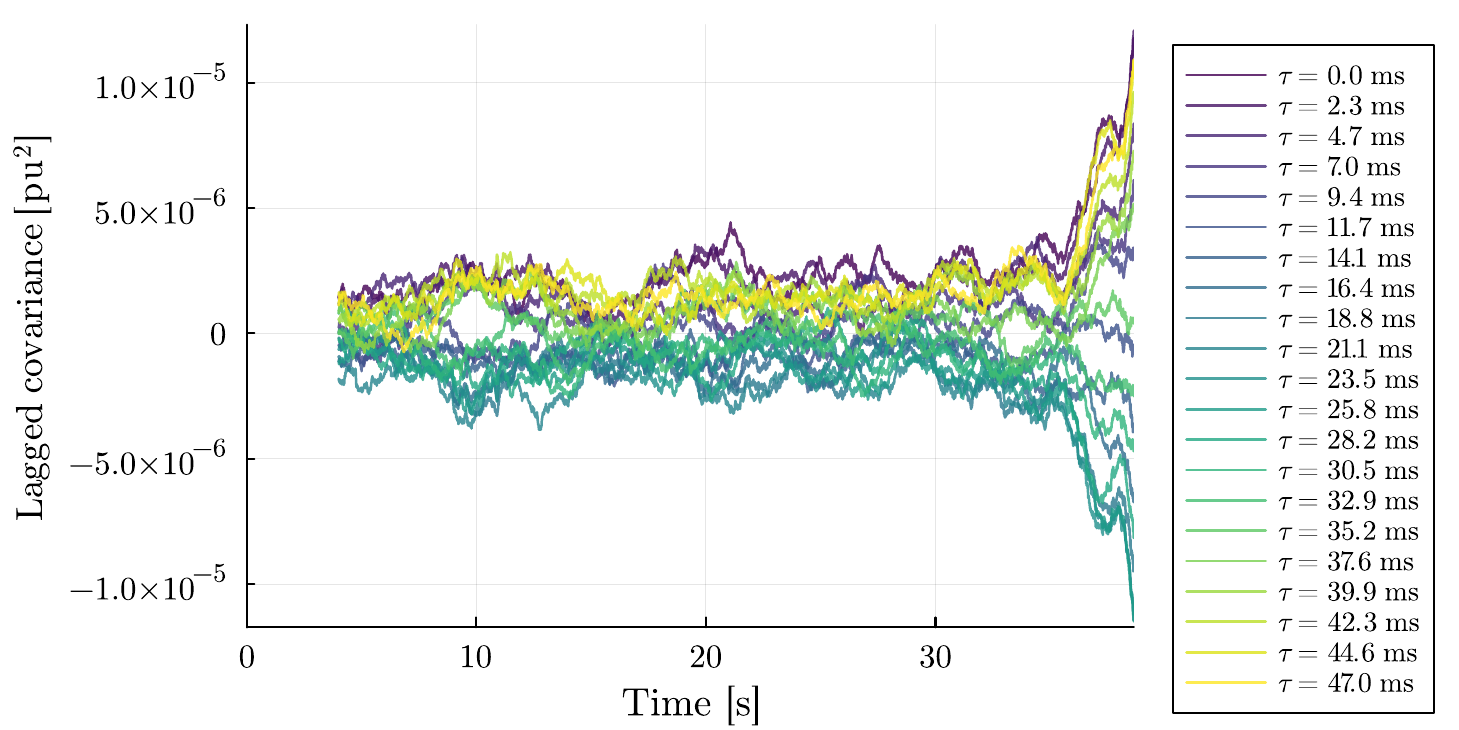}
			%		\vspace{-10mm}
			\caption{}
			\label{fig:lag_covar}
		\end{subfigure}
		\begin{subfigure}[b]{ \columnwidth}
			\centering
			\includegraphics[width=\columnwidth,trim=0 0 0 0, clip]{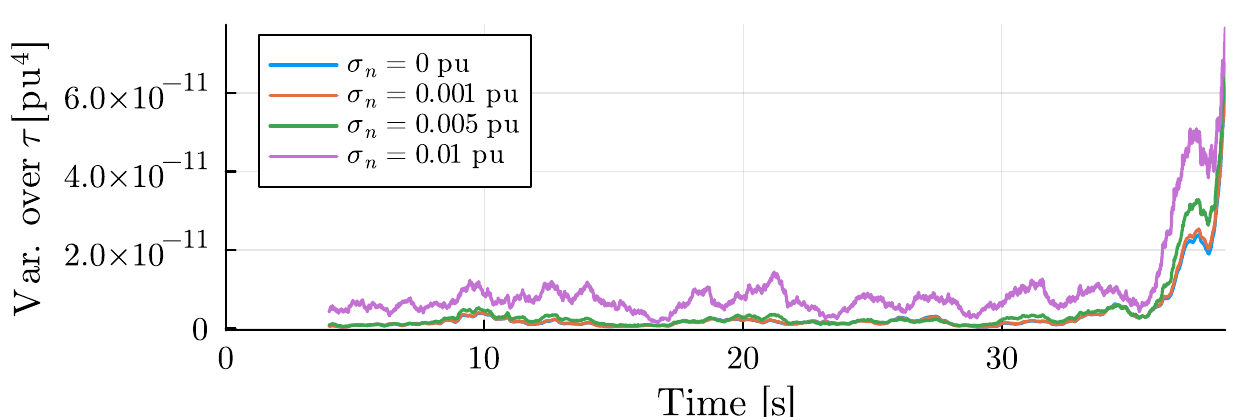}
			\caption{}
			\label{fig:var_lag_covar}
		\end{subfigure}
		\caption{(a) Lagged covariance across different lags, $\tau$, and (b) variance thereof, for the covariance of the bus 2 and bus 3 voltage magnitudes, for scenario 1.}
		\label{fig:lag_metrics}
	\end{figure}
	
	Furthermore, as expected from Section~\ref{sec:lagged_cov}, the lagged covariance exhibits a ``fanning out'' pattern as the bifurcation is approached, as shown in Fig.~\ref{fig:lag_covar}. The resulting increase in the variance of the lagged covariance is shown in Fig. \ref{fig:var_lag_covar}, along with the covariance-related robustness to measurement noise.
	However, these indicators, like those of variance and autocorrelation, rely on sufficient observability for the chosen measurement signals.   
	
	\subsection{Removing the Need for Manual Choice of  Measurements with the Largest Eigenvalue of the Covariance Matrix}
	
	Despite the observed benefits of the metrics considered so far, there remains the question of modal observability and what signal(s) to choose to observe and/or base an early warning system around. Such a choice is further complicated by the fact that the modal observability will be different for different modes (and therefore mechanisms of oscillatory instability). Therefore, we might consider the largest eigenvalue of the covariance matrix which inherently captures the direction of maximum variance in the system (Section \ref{sec:meth:eigcov}), while maintaining the benefits of robustness against noise.
	
\begin{figure}[hbtp]
		\centering
		\includegraphics[width=\columnwidth,trim=0 0 0 0, clip]{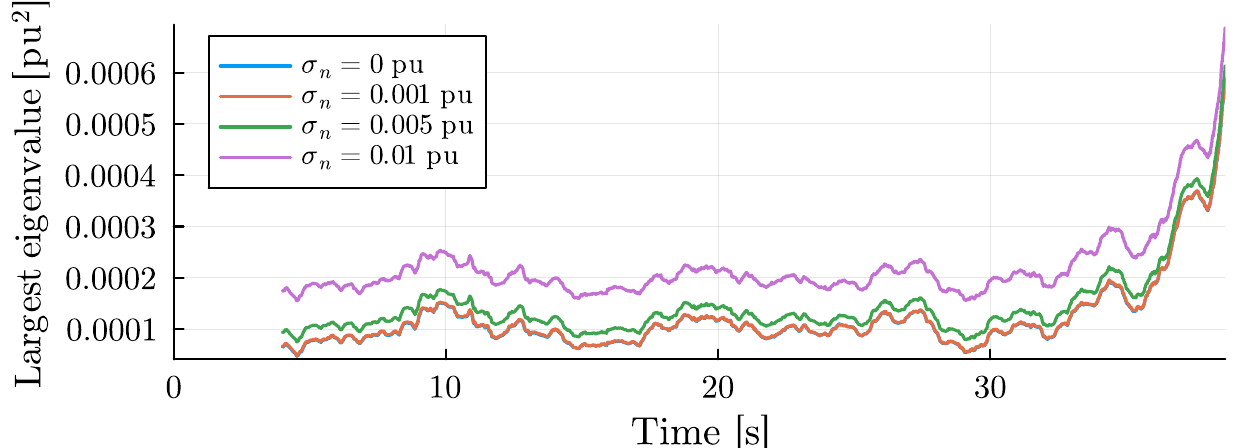}
		\caption{Largest eigenvalue of the covariance matrix (considering only local generator measurements), for scenario 1 (GFM SSO).}
		\label{fig:cov_eigs_gfm}
		\vspace{-5mm}
	\end{figure}

	For this test, we choose to formulate the covariance matrix using only the measurements local to the generators on the system: the magnitudes and angles of the voltages at the connection bus and the currents being exported. These are chosen since they are the locations that are most likely to include measurement equipment, and also to highlight the capability even with a limited set of measurements. We can see from Fig. \ref{fig:cov_eigs_gfm} that the largest eigenvalue of the covariance matrix successfully displays indications of CSD, while being largely robust to the measurement noise. This indicator successfully flags early warning in all 10 runs (with median $\zeta_b=1.00\%$, $5.6~\text{s}$ before the bifurcation), with similar warning margin as the variance with no PMU noise at all (median $\zeta_b=0.99\%$), and the same is true with $\sigma_n=0.01~\text{pu}$.
    Additionally, warning is flagged for every PMU noise and excitation level tested.
	
    \subsection{Quantitative Comparison of Early Warning Indicators}
\label{sec:results:quantitative}

A summary of the early warning performance across the 10 stochastic runs, as discussed throughout this section, is provided in Table~\ref{tab:seed_results}. Scenario 2 is not included, since no indicator flags early warning for $\sigma_l = 0.1\%$ (Section~\ref{sec:GFLresults}).

\renewcommand{\arraystretch}{1.1}
\begin{table}[hbtp]
	\centering
	\caption{\textsc{Early Warning Across the 10 Stochastic Runs (Scenario 1, $\sigma_l = 0.1\%$): Damping Ratio of the Bifurcating Mode When the Early Warning is Flagged}}
	\label{tab:seed_results}
	\begin{tabularx}{\columnwidth}{
			>{\raggedright\arraybackslash\hsize=1.6\hsize}X |
			>{\centering\arraybackslash\hsize=0.55\hsize}X |
			>{\centering\arraybackslash\hsize=0.55\hsize}X |
			>{\centering\arraybackslash\hsize=1.3\hsize}X
		}
		\hline
		\textbf{Indicator} & $\boldsymbol{\sigma_n}$ \textbf{[pu]} & \textbf{Flagged} & $\boldsymbol{\zeta_b}$ \textbf{[\%], median (range)} \\
		\hline
		\arrayrulecolor{softgray}
		Variance, bus 2 & 0 & 10/10 & 0.99 (0.16--1.93) \\
		\hline
		Variance, bus 2 & 0.001 & 10/10 & 0.86 (0.16--1.40) \\
		\hline
		Variance, bus 2 & 0.005 & 7/10 & 0.47 (0.24--0.89) \\
		\hline
		Variance, bus 2 & 0.01 & 1/10 & 0.24 \\
		\hline
		Covariance, buses 2~\&~3 & 0.005 & 8/10$^{*}$ & 0.71 (0.17--1.41) \\
		\hline
		Covariance, buses 2~\&~3 & 0.01 & 5/10$^{*}$ & 0.27 (0.24--1.29) \\
		\hline
		Largest eigenvalue & 0.005 & 10/10 & 1.00 (0.17--1.94) \\
		\hline
		Largest eigenvalue & 0.01 & 10/10 & 1.00 (0.16--1.94) \\
		\hline
	\end{tabularx}
	\par\vspace{1mm}{\footnotesize $^{*}$Excluding two false warnings within $1~\text{s}$ of the start of the ramp.}
    \vspace{-2.5mm}
\end{table}

    \vspace{-2.5mm}
	\subsection{Comment on Computational Efficiency}
	
	To determine the feasibility of real-time operation for the investigated metrics, we consider how long it takes to calculate them for a single $2~\text{s}$ window, downsampled to $50~\text{Hz}$ to be representative of PMU rates. Note, real-time feasibility necessitates that the computation is performed before the next sample, and with $50~\text{Hz}$ the corresponding margin is $20~\text{ms}$. The results are displayed in Table~\ref{tab:comp_times}, revealing that the studied metrics require negligible computational cost, and confirming their feasibility for real-time operation. Note, the time reported for the variance of the lagged covariance is the additional time to calculate the variance across the 21 lags.
	The time stated for the largest eigenvalue of the covariance matrix includes calculation of the variances and covariances to populate the matrix (containing the local generator measurements as in the earlier tests), in addition to calculation of the largest eigenvalue. The tests were performed on an Intel® Core™ Ultra 7 265U CPU @ 2.10 GHz with 16 GB of installed RAM. The times reported are the maximum of 100 runs.
	
\renewcommand{\arraystretch}{1.1}
\begin{table}[hbtp]
		\centering
		\caption{\textsc{Computation Times for} 2~s \textsc{Window and} 50 Hz \textsc{Sampling Rate (Real-Time Feasible if Time $<$ 20,000} $\mu$s)}
		\begin{tabularx}{\columnwidth}{
						>{\raggedright\arraybackslash\hsize=2.0\hsize}X |
						>{\centering\arraybackslash\hsize=0.6\hsize}X |
						>{\centering\arraybackslash\hsize=0.4\hsize}X
					}
				\hline
				\textbf{Metric} & \textbf{Time ($\mu$s)} & \textbf{Feasible} \\
				\hline
				\arrayrulecolor{softgray}
				Variance & 1.41 & \checkmark \\
				\hline
				Lag-1 autocorrelation & 5.87 & \checkmark \\
				\hline
				Covariance & 1.44 & \checkmark \\
				\hline
				Lagged covariance (21 lags) & 3.02 & \checkmark \\
				\hline
				Variance of lagged covariance & 0.375 & \checkmark \\
				\hline
				Largest eigenvalue of covariance matrix & 19.9 & \checkmark \\
				\hline
			\end{tabularx}
		\label{tab:comp_times}
		\vspace{-5mm}
	\end{table}
	
	\section{Conclusions}
	This paper has investigated the early warning capability of statistical indicators of critical slowing down during the onset of SSOs caused by GFMs and GFLs. Furthermore, the impact of measurement noise and different levels of stochastic load fluctuations has been studied. It was found that covariance-based indicators, and especially the largest eigenvalue of the covariance matrix, represent strong early warning signals that are robust to measurement noise. Furthermore, the computational efficiency and real-time feasibility of the statistical metrics are highlighted.
	
	Across 10 stochastic simulations for the GFM-related SSO case study, with realistic PMU noise, the largest eigenvalue of the covariance matrix flagged early warning every time, with a median value of the bifurcating mode's damping ratio of $1.00\%$ at the moment of warning, even when the PMU noise was doubled.
	Whereas, the variance (the typical indicator of critical slowing down) flags early warning in only 7 of the runs, with median damping ratio of $0.47\%$, 
	and when the measurement noise level was doubled, in only 1 run.  
	
	The concept of modal visibility is explored more generally, including the need for sufficient modal excitation and observability above noise for early warning systems to work in ambient conditions. In particular, a case study displayed no early warning from any measurements during the onset of an SSO related to a GFL when subject to realistic PMU noise, except a single warning very close to the onset of instability at the highest level of stochastic excitation tested. This highlights a scenario in which destabilising oscillations can be unobservable on ambient power system measurements. Therefore, future work will investigate the possibility to develop an analytical metric for ambient modal visibility to identify dangerous modes with poor visibility and inform the design of injection-based early warning mechanisms. 
	
	Furthermore, several avenues for extension of the work are possible, including utilising the statistical indicators as inputs to machine learning models for early warning systems.
	
	\bibliographystyle{IEEEtran}
	\bibliography{bibFile}
	\hfill
	
\end{document}